\documentclass[preprint,12pt]{elsarticle}

\usepackage[T1]{fontenc}
\usepackage{lmodern}
\usepackage{amsmath,amssymb}
\usepackage{booktabs}
\usepackage{graphicx}
\usepackage[normalem]{ulem}
\usepackage{tikz-feynman}
\usepackage{booktabs,tikz}
\usepackage[table]{xcolor}

\usetikzlibrary{shapes.misc}
\tikzfeynmanset{compat=1.1.0}

\journal{Physics Letters B}

\usepackage[colorlinks=true,allcolors=blue]{hyperref}
\hypersetup{
  pdftitle  = {Long-distance QCD effects and strange quark mass suppression in D0 to two photons},
  pdfauthor = {Lovro Dulibi\'{c}, Bla\v{z}enka Meli\'{c}, Alexey A. Petrov}
}

\newcommand{\dd}{\mathrm{d}}
\newcommand{\Ord}{\mathcal{O}}

\newcommand{\qq}{\langle\bar qq\rangle}
\newcommand{\fg}{f_\gamma}
\newcommand{\ftg}{f_{3\gamma}}

\newcommand{\ubar}{\bar u}

\newcommand{\Dgg}{D^0\to\gamma\gamma}

\newcommand{\BR}{\mathcal{B}}
\newcommand{\GeV}{\,\mathrm{GeV}}
\newcommand{\MeV}{\,\mathrm{MeV}}

\newcommand{\PaperTitle}{%
  Long-distance QCD effects and strange quark mass suppression in $D^0\to\gamma\gamma$%
}
\newcommand{\AuthorDulibic}{Lovro Dulibi\'{c}}
\newcommand{\AuthorMelic}{Bla\v{z}enka Meli\'{c}}
\newcommand{\AuthorPetrov}{Alexey A. Petrov}

\tikzset{
  mesonblob/.style = {
    circle, draw, fill=black!8, minimum size=14pt, inner sep=1pt
  },
  weakvertex/.style = {
    rectangle, fill=black, minimum size=4pt, inner sep=0pt
  },
  insertion/.style = {
    cross out, draw, minimum size=5pt, inner sep=0pt
  }
}

\newcommand{\BeginDiagram}{%
  \begin{tikzpicture}[
    x=1cm,
    y=.86cm,
    baseline=(current bounding box.center),
    every node/.style={font=\scriptsize}
  ]
    \path[use as bounding box] (-2.25,-1.35) rectangle (2.95,1.85);
    \begin{feynman}
}
\newcommand{\EndDiagram}{%
    \end{feynman}
  \end{tikzpicture}%
}
\newcommand{\DiagramPanel}[2]{%
  \begin{minipage}[t]{.48\linewidth}
    \centering
    #1\par\smallskip
    {\small #2}
  \end{minipage}%
}

\newcommand{\PointTriangle}{%
  \BeginDiagram
  \vertex[mesonblob,label=left:$D^0$] (d) at (-1.65,0) {};
  \vertex[weakvertex,label={[yshift=0pt,xshift=5pt]below:$O_{1,2}$}] (w) at (-.4,0) {};
  \vertex[dot] (t) at (1.05,.8) {};
  \vertex[dot] (b) at (1.05,-.8) {};
  \vertex (g1) at (2.6,1.1) {$\gamma_1$};
  \vertex (g2) at (2.6,-1.1) {$\gamma_2$};
  \diagram*{
    (d)--[fermion,bend left=26,edge label=$c$](w),
    (w)--[fermion,bend left=26,edge label=$\bar u$](d),
    (w)--[fermion,edge label=$q$](t)--[fermion](b)--[fermion](w),
    (t)--[photon](g1),
    (b)--[photon](g2)
  };
  \EndDiagram%
}

\newcommand{\RadiativeMatching}{%
  \BeginDiagram
  \vertex (c) at (-1.85,0) {$c$};
  \vertex[dot] (h) at (-1.05,0) {};
  \vertex[weakvertex,label=below:$O_1^q$] (w) at (.2,0) {};
  \vertex (u) at (2.65,0) {$u$};
  \vertex[dot] (a) at (-.25,1.2) {};
  \vertex[dot] (b) at (1.15,1.1) {};
  \vertex (g) at (2.6,1.55) {$\gamma$};
  \diagram*{
    (c)--[fermion](h)--[fermion](w)--[fermion](u),
    (w)--[fermion,edge label=$q$](a)--[fermion](b)--[fermion](w),
    (h)--[gluon,bend left=28,edge label=$g$](a),
    (b)--[photon](g)
  };
  \EndDiagram%
}

\newcommand{\SpectatorDiagram}[3]{%
  \BeginDiagram
  \vertex[mesonblob,label=left:$D^0$,label={[yshift=-5pt]below:{#2}}] (d) at (-1.65,0) {};
  \vertex[weakvertex,label=above:{#1}] (w) at (.85,.4) {};
  \vertex[dot] (s) at (.1,-.75) {};
  \vertex (g1) at (2.65,1.05) {$\gamma_1$};
  \vertex (g2) at (2.65,-.9) {$\gamma_2$};
  \diagram*{
    (d)--[fermion,bend left=20,edge label=$c$](w),
    (w)--[fermion,edge label=$u$](s)--[fermion,edge label=$\bar u$](d),
    (w)--[photon](g1),
    (s)--[photon](g2)
  };
  \ifnum#3=1
    \node[insertion,fill=white,label=right:$S^{(1)}$] at (.625,.055) {};
  \fi
  \EndDiagram%
}

\newcommand{\CharmDiagram}{%
  \BeginDiagram
  \vertex[mesonblob,label=left:$D^0$] (d) at (-1.65,0) {};
  \vertex[dot] (c) at (-.25,.8) {};
  \vertex[weakvertex,label=below:$O_7$] (w) at (.85,-.1) {};
  \vertex (g1) at (2.65,-.45) {$\gamma_1$};
  \vertex (g2) at (2.65,1.1) {$\gamma_2$};
  \diagram*{
    (d)--[fermion,edge label=$c$](c)--[fermion](w),
    (w)--[fermion,bend left=28,edge label=$\bar u$](d),
    (w)--[photon](g1),
    (c)--[photon](g2)
  };
  \EndDiagram%
}

\newcommand{\PhotonDADiagram}[2]{%
  \BeginDiagram
  \vertex[mesonblob,label=left:$D^0$] (d) at (-1.65,0) {};
  \vertex[weakvertex,label={[yshift=0pt,xshift=5pt]below:$O_{1,2}$}] (w) at (-.4,0) {};
  \vertex[dot] (e) at (.55,.8) {};
  \vertex[mesonblob,label=below:{#2}] (p) at (1.55,-.1) {};
  \vertex (g1) at (2.65,1.15) {$\gamma_1$};
  \vertex (g2) at (2.8,-.1) {$\gamma_2$};
  \diagram*{
    (d)--[fermion,bend left=26,edge label=$c$](w),
    (w)--[fermion,bend left=26,edge label=$\bar u$](d),
    (w)--[fermion](e)--[fermion,edge label=$q$](p),
    (p)--[fermion,bend left=23](w),
    (e)--[photon](g1),
    (p)--[photon](g2)
  };
  \ifnum#1=1
    \node[insertion,fill=white,label={[yshift=-2pt,xshift=6pt]above left:$m_q$}] at (-.0675,.28) {};
  \fi
  \EndDiagram%
}

\newcommand{\PhotonThreeParticle}{%
  \BeginDiagram
  \vertex[mesonblob,label=left:$D^0$] (d) at (-1.65,0) {};
  \vertex[weakvertex,label={[yshift=0pt,xshift=5pt]below:$O_{1,2}$}] (w) at (-.4,0) {};
  \vertex[dot] (h) at (.05,.65) {};
  \vertex[dot] (e) at (.8,1.05) {};
  \vertex[mesonblob,label=below:{$\mathcal A,\mathcal V$}] (p) at (1.65,-.1) {};
  \vertex (g1) at (2.65,1.4) {$\gamma_1$};
  \vertex (g2) at (2.85,-.1) {$\gamma_2$};
  \diagram*{
    (d)--[fermion,bend left=26,edge label=$c$](w),
    (w)--[fermion,bend left=26,edge label=$\bar u$](d),
    (w)--[fermion](h)--[fermion,edge label=$q$](e)--[fermion](p),
    (p)--[fermion,bend left=23](w),
    (h)--[gluon](p),
    (e)--[photon](g1),
    (p)--[photon](g2)
  };
  \EndDiagram%
}

\begin{document}

\begin{frontmatter}

\title{\PaperTitle}

\author[rbi]{\AuthorDulibic\corref{cor1}}
\ead{ldulibic@irb.hr}
\cortext[cor1]{Corresponding author}
\author[rbi]{\AuthorMelic}
\author[usc]{\AuthorPetrov}

\affiliation[rbi]{organization={Ru{\dj}er Bo\v{s}kovi\'{c} Institute},
            addressline={Bijeni\v{c}ka cesta~32},
            postcode={10000},
            city={Zagreb},
            country={Croatia}}

\affiliation[usc]{organization={Department of Physics and Astronomy, University of South Carolina},
            city={Columbia},
            state={SC},
            postcode={29208},
            country={USA}}

\begin{abstract}
We revisit the analysis of long-distance effects to the flavor-changing neutral-current (FCNC) decay $D \to \gamma\gamma$. The Glashow-Iliopoulos-Maiani (GIM) mechanism ensures that the leading Cabibbo-Kobayashi-Maskawa (CKM) amplitude is proportional to the difference of the light $s$ and $d$ quark contributions, making it extremely sensitive to long-distance QCD effects. Because the leading contributions, both the perturbative annihilation graph and the QCD-enhanced $c\to u\gamma$ vertex, give amplitudes of order $m_s^2$, it is important to analyze the structure of the $1/m_c$ expansion to identify possible terms proportional to fewer powers of $m_s$. We calculate the factorizable annihilation amplitude in which one photon couples through its light-cone distribution amplitudes. The response of the quark condensate to the electromagnetic field supplies one chirality flip, resulting in a contribution that is of parametrically leading power in the strange quark mass. Its contribution is confined to the CP-odd  part of the decay amplitude, although it is numerically rather small. 
\end{abstract}


\end{frontmatter}

\section{Introduction}\label{Sec:Intro}

The rare decay $D^0\to\gamma\gamma$ probes flavor-changing neutral currents (FCNC) in the up-quark sector. In the Standard Model, the \(d\) and \(s\) quarks have the same electric charge and enter the amplitude with nearly equal and opposite Cabibbo--Kobayashi--Maskawa factors \(\lambda_q=V_{cq}^{*}V_{uq}\). Using CKM unitarity, $\lambda_d+\lambda_s+\lambda_b=0$, a decay amplitude for the $D^0\to\gamma\gamma$ transition takes the form
\begin{equation}
  \mathcal{A}\;\propto\;\sum_{q=d,s,b}\lambda_q\,F(m_q^2)
  \;=\;\lambda_s\big[F(m_s^2)-F(m_d^2)\big]+\lambda_b\big[F(m_b^2)-F(m_d^2)\big],
  \label{eq:GIM}
\end{equation}
with $\lambda_s\simeq-\lambda_d\simeq0.22$ and $|\lambda_b|\simeq1.5\times10^{-4}$. Because the internal down-type quarks are light compared with $M_W$ (and $d$, $s$ are light even compared with $m_c$), the first term is tiny, while the second is CKM suppressed. Neglecting \(\lambda_b\), the Glashow--Iliopoulos--Maiani (GIM) cancellation is exact for $m_s=m_d$ \cite{Glashow:1970gm,Burdman:1995te}. The small mass difference between the down-type quarks of the first two families therefore translates into a very large loop-level suppression \cite{BaBar:2011bxy}. This is the opposite of $b\to s\gamma$, where the top-quark loop breaks GIM maximally, which makes two vertices in the corresponding $B$ decay local. In $D$ decays, the hierarchy of scales $m_s < \Lambda < m_c$, where $\Lambda \sim 1$ GeV is a hadronic scale, renders the computation of the $D^0\to\gamma\gamma$ transition challenging, as higher loop and non-perturbative effects make the straight $1/m_c$ expansion unreliable. A similar situation is known to occur in $D^0-\overline{D^0}$ mixing \cite{Dulibic:2025emg}.

Experimentally, the rare decay has not been observed yet. The existing upper bounds on the branching fraction are available from all major heavy flavor experiments, with ${\cal B}(D^0 \to \gamma\gamma) < 2.2\times10^{-6}$ from BaBar (2012) \cite{BaBar:2011bxy}, 
${\cal B}(D^0 \to \gamma\gamma) < 3.8\times10^{-6}$ from BES III (2015) \cite{BESIII:2015kvk}, and 
${\cal B}(D^0 \to \gamma\gamma) < 8.5\times10^{-7}$ from Belle (2016) \cite{Belle:2015pzk}, all at 90\% CL. The bounds are expected to be updated with the new data from the LHCb and Belle II. 

The generic form of the $D^0(p)\to\gamma(k_1,\epsilon_1)\,\gamma(k_2,\epsilon_2)$ decay amplitude can be written using gauge invariance, which allows two structures,
\begin{equation}
  \mathcal{A}=A\Big[(\epsilon_1^*\!\cdot\epsilon_2^*)(k_1\!\cdot k_2)-(\epsilon_1^*\!\cdot k_2)(\epsilon_2^*\!\cdot k_1)\Big]
  +i\,\widetilde{A}\,\varepsilon_{\mu\nu\alpha\beta}\,\epsilon_1^{*\mu}\epsilon_2^{*\nu}k_1^\alpha k_2^\beta ,
  \label{eq:amp}
\end{equation}
corresponding to the two-photon states described by $F_{\mu\nu}F^{\mu\nu}$ (CP even) and $F_{\mu\nu}\tilde F^{\mu\nu}$ (CP odd). As $D^0$ is a $J^P=0^-$ state, the $\widetilde{A}$ structure corresponds to the parity conserving (CP even) amplitude, while the $A$ structure is parity violating (CP odd). The decay width is then,
\begin{equation}
  \Gamma(\Dgg)=\frac{m_D^3}{64\pi}\left(|A|^2+|\widetilde{A}|^2\right).
  \label{eq:width}
\end{equation}
Naively, at the leading order in $1/m_c$ expansion, the decay amplitude for $D^0\to\gamma\gamma$ follows from the FCNC interaction origination from the $|\Delta C|=1$ effective Hamiltonian with an emission of a photon from $c$ or the spectator $\bar u$ legs. The FCNC effective Lagrangian is 
\begin{equation}
  \mathcal{L}_{\rm eff}=-\frac{G_F}{\sqrt2}\Big[\sum_{q=d,s}\lambda_q\big(C_1O_1^q+C_2O_2^q\big)
  + C_7\,O_7+\ldots\Big],
  \label{eq:Leff}
\end{equation}
where we neglect the contributions proportional to $\lambda_b$, we define $O^q_{1,2}$ as the current--current operators built from $(\bar u q)(\bar q c)$ 
\begin{eqnarray}
  O_1^q &=& (\bar u_i\gamma_\alpha(1-\gamma^5) q_i)(\bar q_j\gamma^\alpha(1-\gamma^5) c_j),\, \\
  O_2^q &=& (\bar u_i\gamma_\alpha(1-\gamma^5) q_j)(\bar q_j\gamma^\alpha(1-\gamma^5) c_i),
\end{eqnarray}
and the dipole operator is defined as
\begin{equation}
O_7=\frac{e}{8\pi^2}\,m_c\,\bar u\,\sigma_{\mu\nu}(1+\gamma^5)\,c\,F^{\mu\nu}.
  \label{eq:O7}
\end{equation}
It is often convenient to combine the relevant Wilson coefficients $C_1$ and $C_2$ into the combinations 
\begin{eqnarray}
a_1 &=& C_1+\frac{C_2}{N_c} \ \ \ \text{``color-allowed,'' \ and } \\ 
a_2 &=& C_2+\frac{C_1}{N_c} \ \ \ \text{``color-suppressed.''}
\end{eqnarray}

In what follows, we shortly revisit previous studies of the rare decays taking special attention of the strange quark mass dependence. In the SM all perturbative contributions to $D^0\to\gamma\gamma$, the QCD-enhanced $c\to u\gamma$ dipole vertex~\cite{Greub:1996wn} with spectator emission and the light-quark annihilation loop~\cite{Bosch:2002bv}, are GIM suppressed as $m_s^2/m_c^2$ up to logarithms. 

Analogously to the studies of $D^0-\overline{D^0}$ mixing \cite{Dulibic:2025emg,Golowich:2005pt,Georgi:1992as,Ohl:1992sr}, the exact structure of the transition amplitude warrants more careful investigation. In particular, given that $\Lambda/m_c$ is not a very small number, one can argue that subleading terms in $1/m_c$ expansion, but proportional to a fewer powers of $m_s$, while being parametrically suppressed, might be numerically important \cite{Dulibic:2025emg}. In this letter, we will identify and compute those contributions.

\section{The structure of $D \to \gamma\gamma$ decay amplitude}
\label{sec:amplitude}

Contributions to radiative decays are conventionally divided into short-distance (SD) and long-distance (LD)  (see Figure \ref{fig:pert}). The SD contribution arises from a penguin operator with another photon radiated from the external heavy or light quark lines, while in the LD contribution the incoming charm and up quarks annihilate, through a four-quark operator, into a light quark loop from which the final photons are emitted. 
\subsection{The SD contribution}
\label{sec:SD}

\begin{figure}[t]
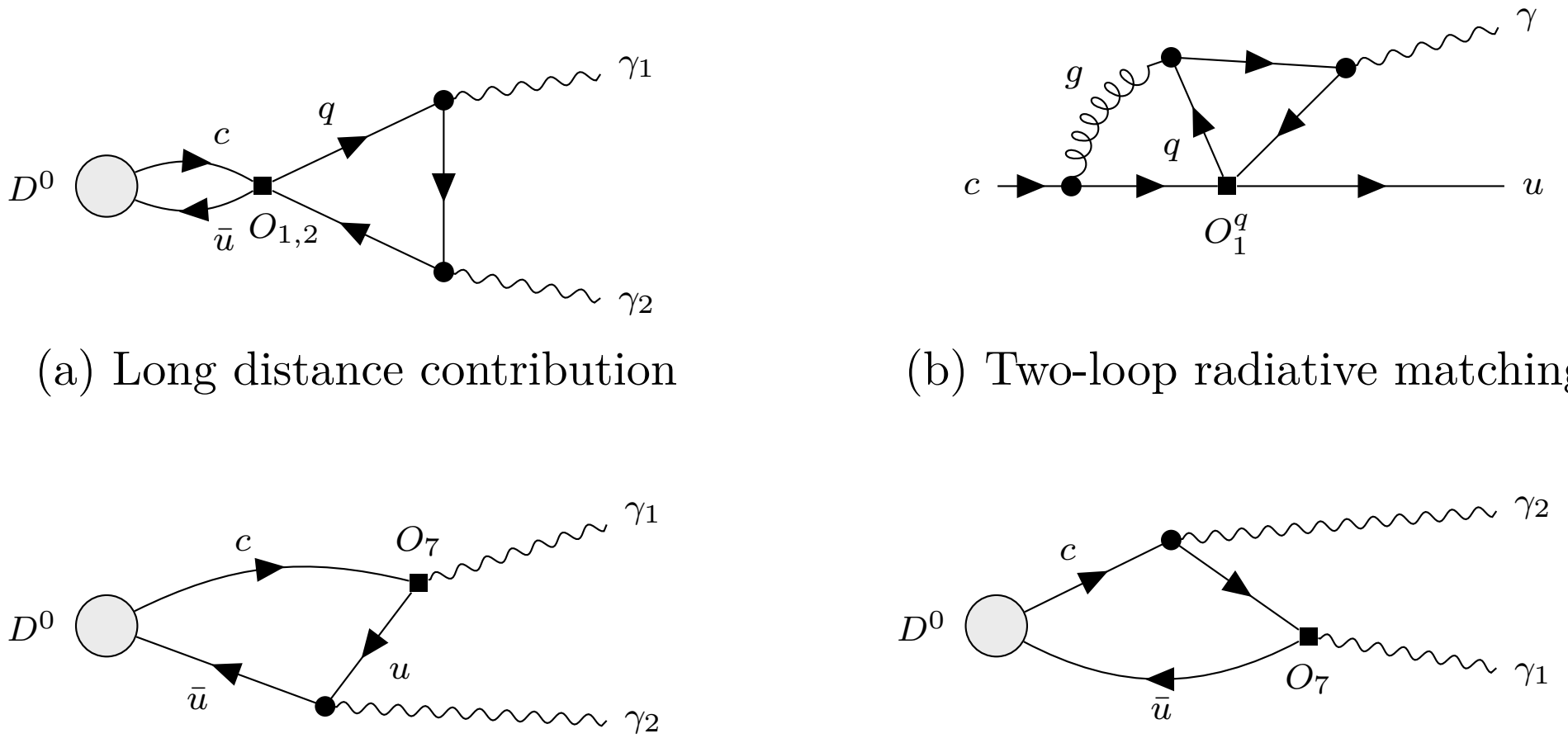

\centering
\DiagramPanel{\PointTriangle}{(a) Long distance contribution}
\hfill\DiagramPanel{\RadiativeMatching}{(b) Two-loop radiative matching}
\par\medskip
\DiagramPanel{\SpectatorDiagram{$O_7$}{}{0}}{(c) Short distance contribution (spectator emission)}
\hfill\DiagramPanel{\CharmDiagram}{(d) Short distance contribution (charm emission)}
\caption{Perturbative contributions. The gray left blob projects onto the $D^0$ state.
  The light flavor is $q=s,d$, with the CKM-weighted difference understood. Panel (b)
  is a representative graph in the complete two-loop on-shell coefficient $C_7^{eff}$; the effective insertion in (c,d) denotes that full coefficient. Both photon
  orderings are included for (a,c,d). The topology (a) also gives the off-shell axial
  triangle when its photons are virtual.}
\label{fig:pert}
\end{figure}

In the SD contribution the flavor change is induced by the electromagnetic dipole (penguin) operator (\ref{eq:O7}), which produces the first photon at a point. The second photon is radiated from one of the external quark lines, either the charm quark or the light antiquark of the $D^0$ (Fig.~\ref{fig:pert}(c,d)). The leading SD contribution to the radiative charm decay (Figure \ref{fig:pert}(c)) is given by the $O_7$ penguin operator, while the diagram with radiation from the heavy quark line (Figure \ref{fig:pert}(d)) is subleading. 

In \cite{Bosch:2002bv}, the authors  analyzed $B_{s,d}\to\gamma\gamma$ in QCD factorization in the heavy-quark limit and applied the framework to $\Dgg$. As a crude estimate they use the result of \cite{Greub:1996wn} for the $c\rightarrow u \gamma$ transition, and consider the second photon emitted from the light quark line. The intermediate propagator
  has virtuality of order $m_D\,\omega$, with $\omega\sim\Lambda_{\rm QCD}$
  the light-quark light-cone momentum. The amplitude is therefore enhanced
  and probes the first inverse moment $\lambda_D^{-1}$ of the $D$-meson
  light-cone distribution amplitude. At leading power in the heavy-quark expansion they find
\begin{equation}
  A_{7}=\widetilde{A}_{7}=\frac{G_F}{\sqrt2}\,\frac{2\alpha}{\pi}\,f_D\,Q_u\,\lambda_s\,C_7^{\rm eff}\,\frac{M_D}{\lambda_D},
  \qquad
  \frac1{\lambda_D}=\int_0^\infty\frac{\dd\omega}{\omega}\,\phi_D^+(\omega),
  \label{eq:spectator}
\end{equation}
where $\phi_D^+$ is the leading light-cone distribution amplitude of the $D$ meson and
$Q_u=\tfrac23$.
The Wilson coefficient $C_7$ is, as usually, modified to include light-quark contributions, resulting in $C_7 \to C_7^{\rm eff}$. The {\it effective} coefficient $C_7^{\rm eff}$ describes the complete $c\to u\gamma$ amplitude, including corrections, and depends on the light-quark masses: 
\begin{equation}
  C_7^{\rm eff}=\frac{\alpha_sC_1}{4\pi}\,\big[f(r_s)-f(r_d)\big],\qquad
  r_q=\frac{m_q^2}{m_c^2},
  \label{eq:a7}
\end{equation}
\begin{equation}
  f(r_q)=r_q\,\big[P_3(\ln r_q)+i\pi P_2(\ln r_q)\big]+\Ord(r_q^{3/2}),
  \label{eq:f}
\end{equation}
where $P_3$ and $P_2$ are polynomials of degree three and two, the full expression $f(r_q)$ is given in Eq.~(16) of Ref.~\cite{Greub:1996wn} and the leading contribution is suppressed by $(m_s/m_c)^2$. 
The enhancement $M_D/\lambda_D$ makes this the leading contribution in the heavy-quark expansion, while the emission of the photon from the $c$-quark line is subleading in the HQE. However, in spite of the SD contribution being leading in the HQE, the amplitude remains proportional to $C_7^{\rm eff}$ and hence suppressed by $m_s^2$.

Assuming $\lambda_D=350\MeV$, with our inputs we obtain an updated estimate for the branching ratio of the SD contribution
\begin{equation}
    \mathcal{B}_{SD}=6.1\times 10^{-10}.
\end{equation}
All our numerical estimates are given at renormalization scale $\mu=1.27$ GeV; with the Fermi constant, CKM matrix elements, and quark masses taken from PDG \cite{ParticleDataGroup:2026}, while the charm meson decay constant is taken from \cite{FlavourLatticeAveragingGroupFLAG:2024oxs}.

%
\subsection{The LD contribution} 
The LD contribution to the radiative charm decay (see Figure \ref{fig:pert}(a)) is governed by the weak effective Lagrangian of Eq.~(\ref{eq:Leff}).

The amplitude for this diagram is well known \cite{Bosch:2002bv}, and we repeat the result here for completeness
\begin{align}
  A_{LD}&=0,\qquad
  \widetilde{A}_{LD}=-\frac{G_F}{\sqrt2}\frac{\alpha}{\pi}f_DQ_d^2N_ca_2\lambda_s
  [g(r_s)-g(r_d)],
\end{align}
where due to the chiral structure of the weak interaction only the parity conserving amplitude survives. The dependence of the amplitude on the loop quark mass is 
\begin{equation}
\label{eq:pt}\\
  g(r_q)=-2-2r_q\left[\ln\frac{1+\sqrt{1-4r_q}}{1-\sqrt{1-4r_q}}-i\pi\right]^2,
\end{equation}
Expanding for small mass of the internal quarks the dependence is
\begin{equation}
  g(r_q)=-2+r_q[-2\ln^2r_q+2\pi^2-4i\pi\ln r_q]+\Ord(r_q^2\ln r_q).
  \label{eq:gexpand}
\end{equation}
After cancellation of contributions with internal $s$ and $d$ quarks and using $m_d=0$, the leading term in the quark mass expansion of the final amplitude of the LD contribution is
\begin{equation}
  \widetilde A_{LD}\simeq\frac{\sqrt2\,G_F\,\alpha\,f_D\,\lambda_s\,a_2}{3\pi}\,
\frac{m_s^2}{M_D^2}\left[\ln\frac{m_s^2}{M_D^2}+i\pi\right]^2
  \label{eq:ptcount}
\end{equation}
Since the quarks running in the loop are down-type, the GIM cancellation among the different flavor contributions is very effective. Mass independent terms cancel exactly leaving only mass dependent terms. Furthermore, because the four-quark operator is purely left-handed, any chirality flip induced by a mass insertion must be compensated by a subsequent mass insertion, leaving only contributions with an even number of mass insertions nonvanishing. Therefore, the leading effect from the LD contribution is quadratic in strange quark mass. We obtain an estimate for the branching ratio from the LD contribution
\begin{align}
    \mathcal{B}_{LD}&=4.5\times 10^{-12},
\end{align}
with the same renormalization scale and inputs as above.

\subsection{Other approaches}

Because the short-distance contribution implies a branching ratio that is significantly smaller than the experimental bounds, it might be advantageous to investigate whether the long-distance effects computed in terms of hadronic degrees of freedom could yield a larger contribution to ${\cal B}(D \to \gamma\gamma)$. 

Indeed, Burdman et al. \cite{Burdman:1995te,Burdman:2001tf} estimated the long-distance contributions using the vector-meson dominance (VMD) approach, together with two-particle ($K^+K^-$) unitarity contributions, and found $\BR_{\rm VMD}=\big(3.5^{+4.0}_{-2.6}\big)\times10^{-8}$.

Another approach used the Heavy Hadron Chiral Perturbation Theory (HH$\chi$PT) Lagrangian in \cite{Fajfer:2001ad}, where they included the anomaly contribution and one-loop $\pi$ and $K$ diagrams. They obtained $\BR_{HH\chi PT}=(1.0\pm0.5)\times10^{-8}$. They also obtained both parity-violating and parity-conserving amplitudes, and found the dominant contribution from the parity-violating one.

However, the VMD and HH$\chi$PT calculations have their own limitations. Each photon carries $E_\gamma=m_D/2\simeq0.93\GeV$, and the kaons in the loops carry momenta of order $1\GeV$, well beyond the natural domain of chiral perturbation theory. VMD relies on vector-meson couplings extrapolated to $q^2=0$ and retains only a few intermediate states, so cancellations implied by quark--hadron duality can be missed. For the related $D\to V\gamma$ modes, it was found that the measured $\BR(D^0\to(\phi,\bar K^{*0})\gamma)$ is at or somewhat above the upper end of SM predictions ~\cite{deBoer:2017que}, suggesting slow convergence of the $1/m_D$, $\alpha_s$ expansion at the charm scale.

Therefore, with all this in mind, we turn to further exploring nonperturbative effects that contribute to the rare charm meson decay. Specifically, we focus on those arising from resolved photons, modeled by photon distribution amplitudes, which we expect to provide a softer GIM suppression than their perturbative counterparts.

\section{Resolved photons} 
\begin{figure}[t]
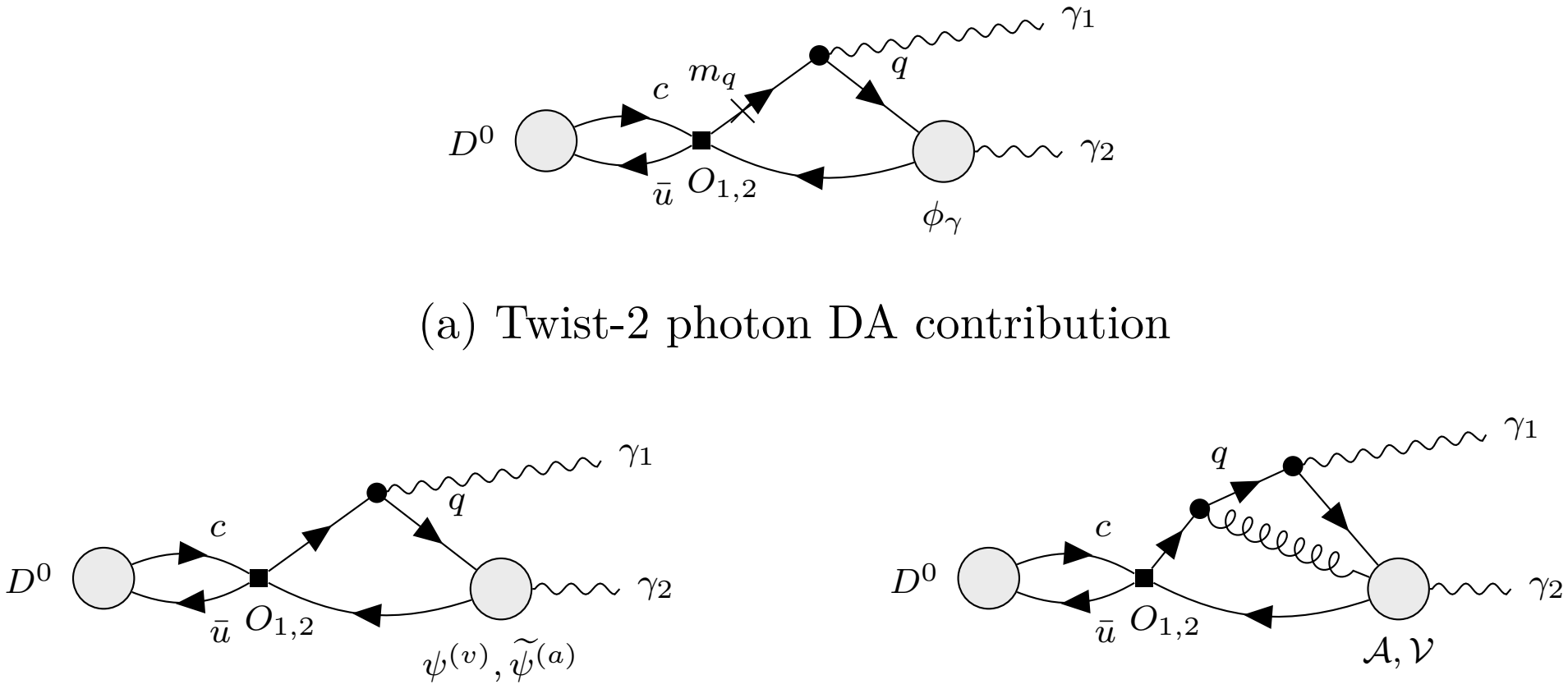

\centering
\DiagramPanel{\PhotonDADiagram{1}{$\phi_\gamma$}}{(a) Twist-2 photon DA contribution}
\par\medskip
\DiagramPanel{\PhotonDADiagram{0}{$\psi^{(v)},\widetilde\psi^{(a)}$}}{(b) Twist-3 (two particle) photon DA contribution}
\hfill\DiagramPanel{\PhotonThreeParticle}{(c) Twist-3 (three particle) photon DA contribution}
\caption{Resolved-photon contributions. The right gray blob denotes a light-cone DA of a photon. 
}
\label{fig:resolved}
\end{figure}
Low-energy contributions in photon emission from a light quark are described non-perturbatively by light-cone photon distribution amplitudes (LCDAs) \cite{Ball:2002ps}. The leading-twist photon distribution amplitude $\phi_\gamma(u)$ is defined
through the matrix element of the chiral-odd tensor operator
$\bar q\,\sigma_{\alpha\beta}\,q$~\cite{Balitsky:1989ry}, 
\begin{equation}
  \langle\gamma(q)|\,\bar q(x)\,\sigma_{\alpha\beta}\,q(-x)\,|0\rangle
  = i\,e_q\,\chi_q\,\langle\bar qq\rangle\,
    \big(\epsilon^*_\alpha q_\beta-\epsilon^*_\beta q_\alpha\big)
    \int_0^1\!du\;e^{i(2u-1)\,q\cdot x}\,\phi_\gamma(u),
\end{equation}
with $\int_0^1 du\,\phi_\gamma(u)=1$.
For massless quarks chirality is conserved order by order in perturbation
theory. A chiral-odd matrix element of this kind can therefore be nonzero only
through spontaneous chiral-symmetry breaking, so its normalisation is
proportional to the quark condensate $\langle\bar qq\rangle$, the chiral-odd
order parameter of QCD. The proportionality constant $\chi_q$ is the magnetic susceptibility of the condensate.

In the LD contribution, with two perturbative photons, the strange quark mass dependence is quadratic. If instead one photon is emitted at long distance through its chiral-odd
leading-twist distribution amplitude, the nonperturbative vacuum supplies one
of the two chirality flips through $\chi\langle\bar qq\rangle$. A single mass
insertion on the light-quark line is then sufficient, and the GIM-breaking
combination becomes
\begin{equation}
  \lambda_s\Big(m_s\,\chi_s\langle\bar ss\rangle-m_d\,\chi_d\langle\bar dd\rangle\Big)
  \qquad\text{instead of}\qquad
  \lambda_s\big(m_s^2-m_d^2\big).
\end{equation}
The GIM suppression is thus weakened by one power of the light-quark mass and the missing power is replaced by the hadronic scale $\chi\langle\bar qq\rangle$.

This is the exact mechanism we aim to investigate in order to capture the enhancing contributions to $D \to \gamma\gamma$. 
Indeed, resolved-photon corrections have been found important for radiative heavy-meson transitions such as $D^*\to D\gamma$~\cite{Li:2020rcg}.

\subsection{The photon DA contributions}
To describe a photon produced at long distances by a quark-antiquark pair we use the definitions of Refs.~\cite{Ball:1998sk,Ball:2002ps,Janowski:2021yvz} and keep the contributions up to twist three. For light-like $x$, in Fock-Schwinger gauge, $\langle\gamma|\equiv\langle\gamma(q,\varepsilon)|$ and $\ubar=1-u$, the two-particle DAs are
\begin{align}
  \langle\gamma|\bar q(0)\sigma_{\mu\nu}q(x)|0\rangle
  &=ieQ_q\,\fg^q\,\big(\varepsilon^*_\mu q_\nu-\varepsilon^*_\nu q_\mu\big)
  \int_0^1\!\dd u\,e^{i\ubar\,q\cdot x}\,\phi_\gamma(u),
  \label{eq:photonDA}\\
  \langle\gamma|\bar q(0)\gamma_\mu q(x)|0\rangle
  &=-ieQ_q\ftg\big[(q\!\cdot\!x)\,\varepsilon^*_\mu-(\varepsilon^*\!\!\cdot\!x)\,q_\mu\big] \int_0^1\!\dd u\,e^{i\ubar\,q\cdot x}\,\psi^{(1)}_{(v)}(u),
  \label{eq:DAv}\\
  \langle\gamma|\bar q(0)\gamma_\mu\gamma_5q(x)|0\rangle
  &=-\tfrac14\,eQ_q\ftg\,\epsilon_{\mu\nu\alpha\beta}\,\varepsilon^{*\nu}q^\alpha x^\beta
  \int_0^1\!\dd u\,e^{i\ubar\,q\cdot x}\,\psi^{(a)}(u),
  \label{eq:DAa}
\end{align}
with $\psi^{(1)}_{(v)}(u)=\int_0^u\dd u'\,\psi^{(v)}(u')$. We use the asymptotic form of the leading twist-2 DA 
\begin{equation}
    \phi_\gamma(u)=6u\ubar.
\end{equation} 
The twist-2 DA is chiral-odd, whereas the vector and axial-vector two-particle DAs of twist-3 are chiral-even. The three-particle DAs of twist-3 are also chiral-even and are defined by the following non-local light-cone matrix elements:
\begin{align}
  &\langle\gamma|\bar q(0)\gamma_\mu\gamma_5\,g_sG_{\rho\sigma}(vx)\,q(x)|0\rangle\nonumber\\
  &\qquad=eQ_q\ftg\,q_\mu\,\epsilon_{\rho\sigma\alpha\beta}\,q^\alpha\varepsilon^{*\beta}
  \!\int\!\mathcal D\alpha\,e^{i(\alpha_2+v\alpha_3)q\cdot x}\,\mathcal A(\alpha),\nonumber\\
  &\langle\gamma|\bar q(0)\gamma_\mu\,g_sG_{\rho\sigma}(vx)\,q(x)|0\rangle\nonumber\\
  &\qquad=-ieQ_q\ftg\,q_\mu\big(q_\rho\varepsilon^*_\sigma-q_\sigma\varepsilon^*_\rho\big)
  \!\int\!\mathcal D\alpha\,e^{i(\alpha_2+v\alpha_3)q\cdot x}\,\mathcal V(\alpha),
  \label{eq:DA3p}
\end{align}
where $\mathcal D\alpha=\dd\alpha_1\dd\alpha_2\dd\alpha_3\,\delta(1-\alpha_1-\alpha_2-\alpha_3)$ and
$\alpha_{1,2,3}$ are the momentum fractions of the quark, the antiquark, and the gluon, respectively.

The twist-two DA is normalised by the magnetic susceptibility of the quark
condensate~\cite{Ioffe:1983ju}, $\fg^q=\chi_q\langle\bar qq\rangle$, and the twist-three DAs by $\ftg$. By truncating the conformal expansion to next-to-leading conformal spin and applying the QCD equations of motion, with  $\xi=2u-1$ and
$w=3\omega^V_\gamma-\omega^A_\gamma$, the twist-3 photon DAs are parametrized by
\begin{align}
  \psi^{(v)}&=5(3\xi^2-1)+\tfrac{15}{64}\,w\,(3-30\xi^2+35\xi^4)+\Delta\psi^{(v)},\nonumber\\
  \psi^{(a)}&=\tfrac52\,(1-\xi^2)(5\xi^2-1)\big(1+\tfrac{3}{16}\,w\big)+\Delta\psi^{(a)},\nonumber\\
  \mathcal V&=540\,\omega^V_\gamma(\alpha_1-\alpha_2)\,\alpha_1\alpha_2\alpha_3^2,\nonumber\\
  \mathcal A&=360\,\alpha_1\alpha_2\alpha_3^2\big[1+\tfrac12\,\omega^A_\gamma(7\alpha_3-3)\big],
  \label{eq:DAshapes}
\end{align}
where we define the combination of twist-three parameters as $w=3\omega^V_\gamma-\omega^A_\gamma$. The terms $\Delta\psi^{(v,a)}$ are light quark mass dependent terms. This dependence stems from equations of motion which relate
the twist-three operators to the twist-two operator \cite{Ball:1998sk}.
Their explicit forms are
\begin{align}
  \Delta\psi^{(v)}(u)&=\tfrac32\,\delta_q\big[2+\ln u+\ln\ubar\big],\nonumber\\
  \Delta\psi^{(a)}(u)&=6\,\delta_q\big[2u\ubar+u\ln u+\ubar\ln\ubar\big],\qquad
  \delta_q=\frac{2m_q\fg^q}{\ftg}.
  \label{eq:massDA}
\end{align}
Through $\delta_q$ these terms carry the twist-two normalisation $\fg$ rather than $\ftg$. The three-particle DAs have no mass terms at this order.

We consider the configuration in which one photon, is emitted perturbatively from the light-quark line, while the second, is formed by the light quark--antiquark pair emerging from the weak vertex and is described by its DA. For all diagrams the colour structure reduces to the suppressed combination of Wilson coefficients $a_2$, the same as for the quark-level LD contribution. 

We have evaluated the diagrams of Fig.~\ref{fig:resolved} directly, keeping the light-quark mass in the propagators. The light-quark fields that form the photon are projected on the Dirac structures
of Eqs.~\eqref{eq:photonDA}--\eqref{eq:DAa}: the tensor (twist two), and the vector and axial
vector (twist three). In the three-particle diagrams, Fig.~\ref{fig:resolved}, the gluon
leaves the hard light-quark propagator in the background gluon field and is absorbed by the
photon, Eq.~\eqref{eq:DA3p}. The photon DA contribution to the amplitude, for one flavor, is given by
\begin{align}
  \widetilde{A}_{DA}(m_q)=-\frac{G_F}{\sqrt2}\,\frac{8\pi\alpha\,Q_d^2\,a_2\,f_D}{M_D^2}\,
  \Bigg[&\underbrace{2m_q\fg^q\big(F_{tw2}(r_q)+F_{tw3}^{2p(m)}(r_q)\big)}_{\text{linear in }m_q}\nonumber\\
  &+\underbrace{\ftg\big(F_{tw3}^{2p}(r_q)-F_{tw3}^{3p}(r_q)\big)}_{\Ord(m_q^2\ln m_q)}\Bigg],
  \label{eq:full}
\end{align}
where the four terms are the twist-two contribution
($F_{tw2}$), the two-particle twist-three contribution, split into two parts -- one arising from the quark-mass terms ($F_{tw3}^{2p(m)}$) and one mass-independent part ($F_{tw3}^{2p}$), and finally the three-particle contribution ($F_{tw3}^{3p}$). 

Isolating the terms leading in mass of the strange quark we find
\begin{equation}\label{eq:ampDAresult}
    \widetilde{A}_{DA}(m_q)=-\frac{G_F}{\sqrt2}\,\frac{8\pi\alpha\,Q_d^2\,a_2\,f_D}{M_D^2}12m_q\chi\qq+\mathcal{O}(m_q^2),
\end{equation}
where the total amplitude for the process can be obtained by simply taking $q\rightarrow s$ with appropriate CKM factors, since the contribution of the $d$ quark vanishes in the $m_d\rightarrow 0$ limit.

In the projection on $\sigma_{\rho\sigma}$ only the mass term of the hard quark
propagator survives the Dirac trace. The full mass dependence comes from the integral over photon DA 
\begin{equation}
  F_{tw2}(r)=\int_0^1\!\dd u\,\frac{\phi_\gamma(u)}{u-r+i0}=3\Big[1-2r+2r(1-r)\,\ell(r)\Big],
  \label{eq:F2}
\end{equation}
where $\ell(r)\equiv\ln[(1-r)/r]-i\pi$. Note that since $r<1$ we pick up an imaginary contribution. 

\begin{figure}
    \centering
    \includegraphics[width=1.\linewidth]{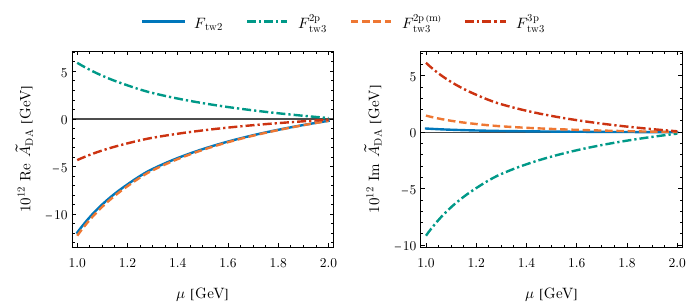}
    \caption{Scale dependence of contributions of various twist. Note the destructive interference of $F_{tw3}^{2p}$ and $F_{tw3}^{3p}$, while $F_{tw2}$ and $F_{tw3}^{2p(m)}$ contributions constructively interfere.}
    \label{fig:result}
\end{figure}

The two-particle DAs of twist three are chiral
even and normalised to a different constant, $\ftg$. They nevertheless contain the
twist-two normalisation through the QCD equations of motion which relate the non-local vector and
axial-vector operators to the tensor operator multiplied by the quark
mass~\cite{Ball:1998sk}. The DAs therefore have the terms $\Delta\psi^{(v,a)}$ of
Eq.~\eqref{eq:massDA}, proportional to $\delta_q=2m_q\fg^q/\ftg$. Their contribution to the amplitude
is independent of $\ftg$ and is governed by
\begin{equation}
  F_{tw3}^{2p(m)}(r)=3\Big[1+6r-2r(1-3r)\,\ell(r)+r\,\ell^2(r)\Big],
  \label{eq:F3m}
\end{equation}
At $r=0$ it equals the twist-two function, $F_{tw3}^{2p(m)}(0)=F_{tw2}(0)$, therefore constructively adding to the leading twist-2 contribution (see Figure \ref{fig:result}). 
This means the light quark mass provides a chirality flip in two places, on the hard quark line and inside the resolved photon. 

The remaining parts of the two-particle DAs and the three-particle
DAs are proportional to $\ftg$ and provide contributions of higher power in $m_q$. The two terms enter Eq.~\eqref{eq:full} with opposite signs and cancel since the axial current is conserved in the chiral limit for each flavor independently. For a single flavor
\begin{equation}
  F_{tw3}^{2p}(0)=F_{tw3}^{3p}(0)=15-2w,
\end{equation}
which is an effective cancellation (see Figure \ref{fig:result}) leaving only terms with an even number of mass insertions in the quark propagator
\begin{align}
  F_3^{2p}(r)-F_3^{3p}(r)={}&-\tfrac52\,(16+3w)\,r\Big[(1-12r+30r^2-20r^3)\,\ell(r)\nonumber\\
  &-\tfrac{11}{3}+20r-20r^2\Big],
  \label{eq:F3diff}
\end{align}
and therefore provide a contribution of second order in the quark mass. The closed forms of both functions are
\begin{align}
  F_3^{2p}(r) ={}& 15-\tfrac{400}{3}r-230r^2+500r^3
     +20r\,\big(4-3r-24r^2+25r^3\big)\,\ell(r) \nonumber\\
   & -w\Big[2-115r+520r^2-645r^3+210r^4 \nonumber\\
   & \quad +\tfrac{15}{2}r\,\big(5-44r+110r^2-100r^3+28r^4\big)\,\ell(r)\Big],
  \label{eq:F32p}\\[4pt]
  F_3^{3p}(r) ={}& 15-280r+570r^2-300r^3
     +60r(1-r)^2(2-5r)\,\ell(r) \nonumber\\
   & -w\Big[2-\tfrac{175}{2}r+370r^2-495r^3+210r^4 \nonumber\\
   & \quad +30r(1-r)^2\big(1-6r+7r^2\big)\,\ell(r)\Big].
  \label{eq:F33p}
\end{align}

The twist-three terms $F^{2p}_{tw3}$ and $F^{3p}_{tw3}$ are
suppressed by two powers of the quark mass as well as by the ratio of the twist-three to the twist-two normalization, $\ftg m_s/(\fg M_D^2)\approx2.6\times10^{-3}$. Large coefficients and the logarithm of the mass partly offset this suppression, but they remain subdominant and amount to about 20\% of the leading photon DA contribution.

Using \eqref{eq:ampDAresult}, for the branching ratio of the photon DA contribution, up to twist-3, we find
\begin{equation}
    \BR_{DA}=2.3\times 10^{-12},
    \label{eq:answer1}
\end{equation}
which is strongly color suppressed. The suppression of $a_2$ is a well-known issue in charm decays. It results from a strong cancellation between $C_2$ and $C_1/N_c$, and different approaches to this problem exist. For example, taking the large $N_c$ limit \cite{Buras:1985xv}, or by phenomenology arguments \cite{Fajfer:2001ad}, both in practice correspond to setting $a_2\to C_2$. The branching ratio is then significantly less sensitive to the scale and reads
\begin{equation}
  \BR_{DA}^{{\rm large}\,N_c}=5.9\times10^{-11}.
  \label{eq:answer2}
\end{equation}

One can show the axial Ward identity is satisfied only after including photon DA contributions up to twist-3. The next contribution is twist-4 and suppressed by $\Lambda^2/M_D^2$ relative to twist two, while higher twists are suppressed by further powers of $\Lambda/M_D$. We do not include these contributions.

\section{Discussions and conclusion}
\label{sec:conclusion}

The long- and short-distance contributions leading in the $1/m_c$ expansion are parametrically suppressed by two powers of the strange quark mass. Nonperturbative contributions arising from photon distribution amplitudes exhibit less GIM suppression -- they depend linearly on the strange quark mass. 

In Table \ref{tab:chirality} we compile, for each contribution, its strange quark mass dependence. The chiral-odd twist-2 contribution $F_{tw2}$ flips chirality due to the light quark condensate so only one mass insertion on the propagator is needed. The EOM terms in the twist-3 two-particle DAs $F_{tw3}^{2p(m)}$ are chiral even and carry two chirality flips -- a mass insertion from EOMs, and the condensate; the propagator provides no mass insertion. 
Therefore, we show that light-cone photon distribution amplitudes flip chirality through the quark condensate, thereby allowing a contribution with a single mass insertion that is parametrically leading.

The resulting branching ratio is given in Eq.~(\ref{eq:answer1}). It can be argued \cite{Buras:1985xv} that the large-$N_c$ limit provides a phenomenologically relevant result quoted in Eq.~(\ref{eq:answer2}). Even though parametrically leading, we find the photon DA contributions are numerically subleading.

\definecolor{flipblue}{RGB}{20,45,105}
\definecolor{leadrow}{RGB}{232,240,248}
\DeclareRobustCommand{\flipm}{\tikz[baseline=-0.6ex]\fill[flipblue] (0,0) circle (0.75ex);}
\DeclareRobustCommand{\flipc}{\tikz[baseline=-0.6ex]\draw[flipblue,line width=1.1pt] (0,0) circle (0.62ex);}
\begin{table}[t]
  \centering
  \footnotesize
  \renewcommand{\arraystretch}{1.0}
  \setlength{\tabcolsep}{5pt}
  \begin{tabular}{lccc}
    \toprule
    & & \multicolumn{2}{c}{Origin of the chirality flips} \\
    \cmidrule(lr){3-4}
    Contribution & DA chirality & propagator & photon DA \\
    \midrule
    SD & -- & \flipm\,\flipm & \\
    LD & -- & \flipm\,\flipm & \\
    \midrule
    $F_{tw2}$ & odd & \flipm & \flipc \\
    $F_{tw3}^{2p(m)}$ & even & & \flipm\,\flipc \\
    $F_{tw3}^{2p}$ & even & \flipm\,\flipm & \\
    $F_{tw3}^{3p}$ & even & \flipm\,\flipm & \\
    \bottomrule
  \end{tabular}
  \caption{Origin of the two chirality flips in each contribution. Filled circles (\flipm) denote a flip from a 
  mass insertion, while open circles (\flipc) denote a flip supplied by the quark condensate, independent of the mass.}
  \label{tab:chirality}
\end{table}

\section*{Acknowledgements}
We acknowledge the support of the Croatian Science Foundation (HRZZ) under the project “Nonperturbative QCD in heavy flavour physics” (IP-2024-05-4427). AAP was supported in part by the U.S. Department of Energy grant DE-SC0024357 and by the U.S. National Science Foundation grant PHY-2609993.

The authors assume full responsibility for the derivations of the results presented in this paper. OpenAI ChatGPT assisted in preparing the manuscript by checking the algebra and grammar and typesetting the figures.

\bibliographystyle{elsarticle-num}
\bibliography{refs}

@article{Glashow:1970gm,
  author = {Glashow, S. L. and Iliopoulos, J. and Maiani, L.},
  title = {Weak Interactions with Lepton-Hadron Symmetry},
  doi = {10.1103/PhysRevD.2.1285},
  journal = {Phys. Rev. D},
  volume = {2},
  pages = {1285--1292},
  year = {1970}
}

@article{Dulibic:2025emg,
    author = "Dulibi{\'c}, Lovro and Meli{\'c}, Bla{\v{z}}enka and Petrov, Alexey A.",
    title = "{Nonperturbative dynamics in D-meson mixing}",
    eprint = "2508.16337",
    archivePrefix = "arXiv",
    primaryClass = "hep-ph",
    reportNumber = "RBI-ThPhys-2025-35, USC-TH-2025-01",
    doi = "10.1007/JHEP12(2025)112",
    journal = "JHEP",
    volume = "12",
    pages = "112",
    year = "2025"
}

@article{FlavourLatticeAveragingGroupFLAG:2024oxs,
    author = "Aoki, Y. and others",
    collaboration = "Flavour Lattice Averaging Group (FLAG)",
    title = "{FLAG review 2024}",
    eprint = "2411.04268",
    archivePrefix = "arXiv",
    primaryClass = "hep-lat",
    reportNumber = "CERN-TH-2024-192, FERMILAB-PUB-24-0785-T",
    doi = "10.1103/nfzp-p5dn",
    journal = "Phys. Rev. D",
    volume = "113",
    number = "1",
    pages = "014508",
    year = "2026"
}

@article{ParticleDataGroup:2026,
   author        = {Takahashi, F. and others},
   collaboration = {Particle Data Group},
   title         = {{Review of Particle Physics}},
   journal       = {Int. J. Mod. Phys. A},
   volume        = {41},
   number        = {22},
   pages         = {2630011},
   year          = {2026},
   doi           = {10.1142/S0217751X26300115}
}

@article{Buras:1985xv,
    author = "Buras, A. J. and Gerard, J. M. and Ruckl, R.",
    title = "{1/n Expansion for Exclusive and Inclusive Charm Decays}",
    reportNumber = "MPI-PAE-PTH-41-85",
    doi = "10.1016/0550-3213(86)90200-2",
    journal = "Nucl. Phys. B",
    volume = "268",
    pages = "16--48",
    year = "1986"
}

@article{Burdman:1995te,
  author = {Burdman, Gustavo and Golowich, Eugene and Hewett, JoAnne L. and Pakvasa, Sandip},
  title = {Radiative Weak Decays of Charm Mesons},
  eprint = {hep-ph/9502329},
  archivePrefix = {arXiv},
  reportNumber = {SLAC-PUB-6692, SLAC-PUB-95-6692, FERMILAB-PUB-94-412-T, UMHEP-415, UH-511-811-94},
  doi = {10.1103/PhysRevD.52.6383},
  journal = {Phys. Rev. D},
  volume = {52},
  pages = {6383--6399},
  year = {1995}
}

@article{Greub:1996wn,
  author = {Greub, Christoph and Hurth, Tobias and Misiak, Mikolaj and Wyler, Daniel},
  title = {The {$c\to u\gamma$} Contribution to Weak Radiative Charm Decay},
  eprint = {hep-ph/9603417},
  archivePrefix = {arXiv},
  reportNumber = {SLAC-PUB-7120, ZU-TH-6-96},
  doi = {10.1016/0370-2693(96)00694-6},
  journal = {Phys. Lett. B},
  volume = {382},
  pages = {415--420},
  year = {1996}
}

@article{Bosch:2002bv,
  author = {Bosch, Stefan W. and Buchalla, Gerhard},
  title = {The Double Radiative Decays {$B\to\gamma\gamma$} in the
             Heavy Quark Limit},
  eprint = {hep-ph/0208202},
  archivePrefix = {arXiv},
  reportNumber = {MPI-PHT-2002-19, LMU-02-04},
  doi = {10.1088/1126-6708/2002/08/054},
  journal = {JHEP},
  volume = {08},
  pages = {054},
  year = {2002}
}

@article{Burdman:2001tf,
  author = {Burdman, Gustavo and Golowich, Eugene and Hewett, JoAnne L. and Pakvasa, Sandip},
  title = {Rare Charm Decays in the {Standard Model} and Beyond},
  eprint = {hep-ph/0112235},
  archivePrefix = {arXiv},
  reportNumber = {SLAC-PUB-9057, LBNL-49074, UH-511-957-01},
  doi = {10.1103/PhysRevD.66.014009},
  journal = {Phys. Rev. D},
  volume = {66},
  pages = {014009},
  year = {2002}
}

@article{Fajfer:2001ad,
  author = {Fajfer, S. and Singer, P. and Zupan, J.},
  title = {The Rare Decay {$D^0\to\gamma\gamma$}},
  eprint = {hep-ph/0104236},
  archivePrefix = {arXiv},
  doi = {10.1103/PhysRevD.64.074008},
  journal = {Phys. Rev. D},
  volume = {64},
  pages = {074008},
  year = {2001}
}

@article{BaBar:2011bxy,
  author = {Lees, J. P. and others},
  collaboration = {BaBar},
  title = {Search for the Decay {$D^0\to\gamma\gamma$} and Measurement
             of the Branching Fraction for {$D^0\to\pi^0\pi^0$}},
  eprint = {1110.6480},
  archivePrefix = {arXiv},
  primaryClass = {hep-ex},
  reportNumber = {SLAC-PUB-14392, BABAR-PUB-11-004},
  doi = {10.1103/PhysRevD.85.091107},
  journal = {Phys. Rev. D},
  volume = {85},
  pages = {091107},
  year = {2012}
}

@article{BESIII:2015kvk,
  author = {Ablikim, M. and others},
  collaboration = {BESIII},
  title = {Search for {$D^0\to\gamma\gamma$} and Improved Measurement
             of the Branching Fraction for {$D^0\to\pi^0\pi^0$}},
  eprint = {1505.03087},
  archivePrefix = {arXiv},
  primaryClass = {hep-ex},
  doi = {10.1103/PhysRevD.91.112015},
  journal = {Phys. Rev. D},
  volume = {91},
  number = {11},
  pages = {112015},
  year = {2015}
}

@article{Belle:2015pzk,
  author = {Nisar, N. K. and others},
  collaboration = {Belle},
  title = {Search for the Rare Decay {$D^0\to\gamma\gamma$} at {Belle}},
  eprint = {1512.02992},
  archivePrefix = {arXiv},
  primaryClass = {hep-ex},
  doi = {10.1103/PhysRevD.93.051102},
  journal = {Phys. Rev. D},
  volume = {93},
  number = {5},
  pages = {051102},
  year = {2016}
}

@article{Ball:2002ps,
  author = {Ball, Patricia and Braun, V. M. and Kivel, N.},
  title = {Photon Distribution Amplitudes in {QCD}},
  eprint = {hep-ph/0207307},
  archivePrefix = {arXiv},
  reportNumber = {IPPP-02-40, DCPT-02-80},
  doi = {10.1016/S0550-3213(02)01017-9},
  journal = {Nucl. Phys. B},
  volume = {649},
  pages = {263--296},
  year = {2003}
}

@article{Li:2020rcg,
  author = {Li, Hua-Dong and L{\"u}, Cai-Dian and Wang, Chao and Wang, Yu-Ming and Wei, Yan-Bing},
  title = {{QCD} Calculations of Radiative Heavy Meson Decays with
             Subleading Power Corrections},
  eprint = {2002.03825},
  archivePrefix = {arXiv},
  primaryClass = {hep-ph},
  doi = {10.1007/JHEP04(2020)023},
  journal = {JHEP},
  volume = {04},
  pages = {023},
  year = {2020}
}

@article{deBoer:2017que,
  author        = "de Boer, S. and Hiller, G.",
  title         = "{Rare radiative charm decays within the standard model and beyond}",
  journal       = "JHEP",
  volume        = "08",
  pages         = "091",
  year          = "2017",
  doi           = "10.1007/JHEP08(2017)091",
  eprint        = "1701.06392",
  archivePrefix = "arXiv",
  primaryClass  = "hep-ph"
}

@article{Balitsky:1989ry,
  author        = "Balitsky, I. I. and Braun, V. M. and Kolesnichenko, A. V.",
  title         = "{Radiative decay $\Sigma^+\to p\gamma$ in quantum chromodynamics}",
  journal       = "Nucl. Phys. B",
  volume        = "312",
  pages         = "509--550",
  year          = "1989",
  doi           = "10.1016/0550-3213(89)90570-1"
}

@article{Ball:1998sk,
  author        = "Ball, P. and Braun, V. M. and Koike, Y. and Tanaka, K.",
  title         = "{Higher twist distribution amplitudes of vector mesons in QCD: formalism and twist-three distributions}",
  journal       = "Nucl. Phys. B",
  volume        = "529",
  pages         = "323--382",
  year          = "1998",
  doi           = "10.1016/S0550-3213(98)00356-3",
  eprint        = "hep-ph/9802299",
  archivePrefix = "arXiv",
  primaryClass  = "hep-ph"
}

@article{Janowski:2021yvz,
  author        = "Janowski, T. and Pullin, B. and Zwicky, R.",
  title         = "{Charged and neutral $\overline{B}_{u,d,s}\to\gamma$ form factors from light cone sum rules at NLO}",
  journal       = "JHEP",
  volume        = "12",
  pages         = "008",
  year          = "2021",
  doi           = "10.1007/JHEP12(2021)008",
  eprint        = "2106.13616",
  archivePrefix = "arXiv",
  primaryClass  = "hep-ph"
}

@article{Ioffe:1983ju,
  author        = "Ioffe, B. L. and Smilga, A. V.",
  title         = "{Nucleon magnetic moments and magnetic properties of vacuum in QCD}",
  journal       = "Nucl. Phys. B",
  volume        = "232",
  pages         = "109--142",
  year          = "1984",
  doi           = "10.1016/0550-3213(84)90364-X"
}

@article{Georgi:1992as,
    author = "Georgi, Howard",
    title = "{D - anti-D mixing in heavy quark effective field theory}",
    eprint = "hep-ph/9209291",
    archivePrefix = "arXiv",
    reportNumber = "HUTP-92-A049",
    doi = "10.1016/0370-2693(92)91274-D",
    journal = "Phys. Lett. B",
    volume = "297",
    pages = "353--357",
    year = "1992"
}

@article{Ohl:1992sr,
    author = "Ohl, Thorsten and Ricciardi, Giulia and Simmons, Elizabeth H.",
    title = "{D - anti-D mixing in heavy quark effective field theory: The Sequel}",
    eprint = "hep-ph/9301212",
    archivePrefix = "arXiv",
    reportNumber = "HUTP-92-A053",
    doi = "10.1016/0550-3213(93)90364-U",
    journal = "Nucl. Phys. B",
    volume = "403",
    pages = "605--632",
    year = "1993"
}

@article{Golowich:2005pt,
    author = "Golowich, Eugene and Petrov, Alexey A.",
    title = "{Short distance analysis of D0 - anti-D0 mixing}",
    eprint = "hep-ph/0506185",
    archivePrefix = "arXiv",
    reportNumber = "WSU-HEP-0503",
    doi = "10.1016/j.physletb.2005.08.023",
    journal = "Phys. Lett. B",
    volume = "625",
    pages = "53--62",
    year = "2005"
}

\end{document}